\documentclass[%
    aps,
    prb,
    reprint,
    superscriptaddress
    amsfonts,
    amsmath,
    amssymb,
    eprint,
    showkeys,
    longbibliography, 
    twocolumn,preprintnumbers,unsortedaddress
    ]{revtex4-2}

\usepackage{graphicx}
\usepackage{dcolumn}
\usepackage{amsmath,amsbsy,amssymb,scalefnt}
\usepackage{lipsum} 
\usepackage{verbatim}
\usepackage{bm}
\usepackage{epstopdf}
\usepackage{amsfonts}
\usepackage{textcomp}
\usepackage{soul}
\usepackage{mathtools}
\usepackage{hyperref}
\usepackage{comment}
\usepackage{fancyhdr}
\usepackage{mathtools}
\usepackage[normalem]{ulem}
\usepackage[x11names]{xcolor}

\begin{document}
\pagestyle{plain}

\title{Quench dynamics of the particle number variance  in  gapless one-dimensional systems}

\author{Giuliano Artale${}^\dagger$}
\email{giuliano.artale@polito.it}

\author{Lorenzo Rossi${}^{\dagger\dagger}$}

\author{Fabrizio Dolcini${}^\dagger$}
\affiliation{${}^\dagger$Dipartimento di Scienza Applicata e Tecnologia del Politecnico di Torino, I-10129 Torino, Italy\\${}^{\dagger\dagger}$ICFO–Institut de Ciencies Fotoniques, The Barcelona Institute of
Science and Technology, 08860 Castelldefels (Barcelona), Spain}
\date{\today}

\begin{abstract}
We show that in a quantum one-dimensional gapless lattice model exposed to a global quantum quench the particle number variance (PNV) features a peculiar dynamical behavior. 
Although the quench dynamics always injects a finite energy into the system, the PNV can either increase or decrease after the quench, depending on the quench protocol parameters.
This reveals a striking departure from the expected correspondence between particle number fluctuations and entanglement entropy, which is found to always grow linearly in time.
Furthermore, we show that Luttinger liquid theory provides the appropriate hydrodynamic description of the dynamics of the PNV, which exhibits a crossover between an intermediate time regime where the PNV magnitude grows logarithmically and a long-time regime where it saturates to a value scaling logarithmically with the subsystem size. This indicates that thermalization is significantly slowed down and can only occur at much longer time scales. The effects are robust against variations of the filling factor and do not depend on whether the underlying lattice model is integrable or chaotic.

\end{abstract}
\maketitle
\section{Introduction}
Recent advances in quantum gas microscopy have enabled the probing of particle number fluctuations in subsystems of cold atom setups, opening up a way to gain information about the correlations governing quantum many-body systems~\cite{Wienand_NatPhys_2024,yefsah_2025,yefsah_2026,schauss_2026}.  In particular, a quite insightful quantity  characterizing the correlation of a subsystem with the rest of the system is the particle number variance (PNV), for two reasons.

First, PNV is crucial in understanding how a generic quantum system thermalizes. Consider, for instance, an isolated quantum many-body system exposed to a global quantum quench.  Even if the global evolution is unitary, thermodynamics leads us to expect that any subsystem~$A$  eventually reaches a steady state with its surroundings~\cite{DAlessio_AdvPhys_2016}. A thermalization {\it sensu stricto} requires that its reduced density matrix $\rho_A(t)$ converges to an equilibrium statistical ensemble $\rho^*$  compatible with the quantities conserved by the dynamics, which in turn implies the convergence of the {\it entire} full counting statistics of the particle number $\hat{N}_A$ in $A$. However, such a strong convergence criterion might not necessarily be fulfilled within experimentally accessible timescales. For instance, conserved quantities need to be transported over long distances in order for equilibrium fluctuations to emerge, as described by hydrodynamics~\cite{Lux_PRA_2014,  PhysRevLett.134.067101}. Thus, probing the $\hat{N}_A$-statistics is key to understanding whether and how a subsystem actually thermalizes. Because in a spatially homogeneous quantum system the average value $\langle \hat{N}_A\rangle$ is constant, the PNV is the first statistical moment containing nontrivial information about thermalization. When the initial state is a classical product state, a classical hydrodynamic theory was shown to accurately describe the fluctuation dynamics and the approach to equilibrium~\cite{Wienand_NatPhys_2024}.
In this respect, an interesting open question emerges: {\it Can genuine quantum signatures   be observed in the dynamics of the PNV when an initial quantum state is considered instead?}

The second motivation  why PNV is relevant is its possible connection to the entanglement entropy (EE), a fundamental measure of quantum correlations between a subsystem and its surroundings.
At equilibrium, EE and  PNV  are known to be mutually related \cite{Song_PRB_2011,Calabrese_EuroPhysLet_2012}.
In one dimensional (1D) systems with conserved particle number, e.g.,  both these quantities feature a universal logarithmic dependence on the subsystem size $\ell$ in ground states of gapless systems, whereas an area law behavior is found in gapped ground states \cite{Song_PRB_2010}.
Moreover, from thermodynamics one expects both EE and PNV to scale extensively in eigenstates with a finite energy density or in finite temperature states.
As far as out of equilibrium conditions are concerned, various studies have explored the connection between PNV and  EE.
For non-interacting fermions, the entanglement spectrum and the full counting statistics of particle number turn out to be in a one-to-one correspondence,  leading to a generalisation of the tight bounds found at equilibrium \cite{Klich_PRL_2009, KieferEmmanouilidis_SciPostPhys_2020}.
For interacting systems, while no general results are known, a growth in entanglement entropy has been found to be accompanied by a related growth in particle number fluctuations, in both theoretical and experimental works  \cite{Hsu_PRB_2009, Lukin_Science_2019,KieferEmmanouilidis_PRL_2020, PhysRevB.100.125139, ghosh_2022}.
Additionally, for generic interacting systems, thermalisation sets a strong expectation: given that a global quench injects a finite energy density, both EE and PNV are expected to grow up to the stationary extensive values predicted by thermodynamics. These results and plausible arguments seem to suggest that EE and PNV are closely connected, and PNV has even been proposed as a tool to probe EE~\cite{Klich_PRL_2009, Song_PRB_2012}.
Yet, the dynamics of PNV is constrained by a local continuity equation, a  restriction that does not hold for EE. This leads to a natural question: {\it Does such an intrinsic difference emerge in the dynamical behavior of these two quantities?}\\

In this paper, we address the above two questions by investigating the PNV in gapless 1D lattice models undergoing a global quantum quench. First, we show that in these systems PNV and EE   exhibit qualitatively very different dynamical behavior. In particular, we numerically demonstrate that PNV can actually {\it decrease} for a significant time window after the quench, in striking contrast with the simultaneous linear growth of entanglement entropy.
Then, we show that this behavior is analytically well described by a Luttinger liquid (LL) theory, which accurately captures the entire crossover from a logarithmic time dependence of the PNV to a stationary regime.
While non-linear processes beyond a LL description will eventually lead to thermalisation \cite{PhysRevA.94.013601}, the initial long range quantum correlations of a LL and the emergent linear hydrodynamic behavior {\it slow down} the build-up of extensive fluctuations and the relaxation to thermalization~\cite{Paul_PRR_2024}.

The paper is organised as follows. In Sec.\ref{sec-2} we describe the interacting fermionic lattice model we focus on, and we present our numerical results demonstrating the different dynamical behavior of EE and PNV. Then, in  Sec.\ref{sec-3}, we show that PNV dynamics is well captured by a quenched LL theory. In Sec.\ref{sec-4} we show the robustness of the results to the breaking of integrability  of the lattice model.
Finally, in Sec.\ref{sec-5} we discuss our results and draw our conclusions.

\section{Lattice Model and quench dynamics}
\label{sec-2}
We consider the 1D lattice model of spinless fermions  described by the Hamiltonian
\begin{eqnarray}
    \mathcal{H}_0  &= &-t_0 \sum_{j=1}^{N-1}(\hat{c}^\dagger_j \hat{c}^{}_{j+1} + \mathrm{H.c}) \nonumber \\
     & &+ V \sum_{j=1}^{N-1}(\hat{n}_j-\frac{1}{2})(\hat{n}_{j+1}-\frac{1}{2}) \quad.
     \label{hamiltonian-tV}
\end{eqnarray}
Here, $N$ denotes the number of lattice sites, $\hat{c}_j$ ($\hat{c}^\dagger_j$) are the fermionic annihilation (creation) operators on site $j$, $\hat{n}_j = \hat{c}^\dagger_j \hat{c}_{j}$ is the fermion number operator, $t_0$ is the hopping amplitude, and $V$ is the strength of the nearest-neighbor density-density interaction. The model is exactly solvable throughout its phase diagram, while its spectrum is gapless for $-2< V/t_0\leq 2$ \cite{LIEB1961407}. A connection to the XXZ model 
\begin{eqnarray}
    \mathcal{H}_{XXZ} &=& J \sum_{j=1}^{N-1}(\hat{S}^x_j \hat{S}^{x}_{j+1} + \hat{S}^y_j \hat{S}^{y}_{j+1} + \Delta \hat{S}^z_j \hat{S}^{z}_{j+1}) 
     \label{hamiltonian-XXZ}
\end{eqnarray}
is established via the Jordan-Wigner transformation, which maps fermions to spins (and vice versa), followed by a $\pi$-rotation around the $z$ axis on every other site, yielding $J = 2t_0$ and $\Delta = V/2t_0$.

The initial state $\rho_0=|\Psi_0\rangle\langle \Psi_0|$ corresponds to the many-body ground state $|\Psi_0\rangle$ of the Hamiltonian (\ref{hamiltonian-tV}), prepared at a filling fraction $n = N_p / N$, where $N_p$ is the total number of particles in the system.
At time $t=0$,  a global quantum quench is performed by suddenly altering the interaction strength, $V_i \rightarrow V_f$, thereby switching the Hamiltonian from $\mathcal{H}_i=\mathcal{H}_0(V_i)$ to $\mathcal{H}_f=\mathcal{H}_0(V_f)$. The state $\rho_0$ undergoes a unitary time evolution $\rho(t)=U(t)\rho_0 U^\dagger(t)$, where $U(t)=\exp(-i \mathcal{H}_f t/\hbar)$ is governed by the post-quench Hamiltonian $\mathcal{H}_f$. For the numerical analysis we adopted   standard Tensor Network  routines: 
the initial state is prepared via Density Matrix Renormalization Group (DMRG) \cite{RevModPhys.77.259,SCHOLLWOCK201196} algorithm, while its evolution is performed with the Time-Evolving Block-Decimation (TEBD)  method~\cite{PAECKEL2019167998}. The number of particles is a constant of motion during the full quench protocol and we  work within the Hilbert space sector corresponding to $N_p$ particles. 
After the quench, we focus on a subsystem $A$ of length $\ell$ (in units of the lattice spacing $a$), centered within a chain with open boundary conditions, and we track the time evolution of the EE and the PNV. The EE is the von Neumann entropy, defined as
\begin{equation}
S_A = -\text{Tr} \left[ \rho_A \log \rho_A \right]\quad,
\end{equation} 
where $\rho_A$ is the reduced density matrix related to $A$, while the PNV is defined as 
\begin{equation}\label{PNV-def}
\mathcal{F}_A = \langle \hat{N}_A^2\rangle - \langle \hat{N}_A\rangle^2\quad,
\end{equation}
where $\hat{N}_A = \sum_{j \in A}\hat{c}_j^\dagger \hat{c}^{}_j$ is the number of particles in $A$. 

\begin{figure}[htbp]
\includegraphics[width=\columnwidth]{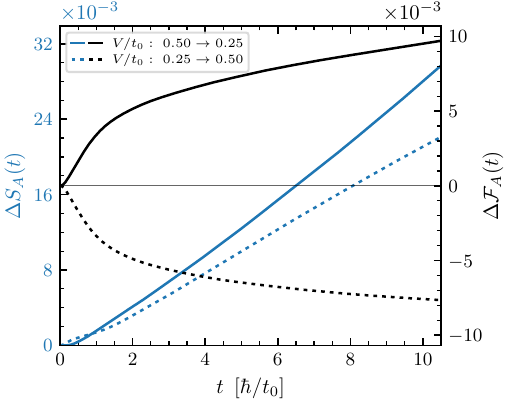}
\caption{Numerical results for the variation of fluctuations $\Delta \mathcal{F}_A(t) = \mathcal{F}_A(t) - \mathcal{F}_A(0)$ (black) and the variation of entanglement entropy $\Delta S_A(t) = S_A(t) - S_A(0)$ (blue) after an interaction quench on the Hamiltonian \eqref{hamiltonian-tV}. The total number of lattice sites is $N=300$ and the size of the subsystem $A$ is $\ell / a = 50$. Two quench protocols are shown: 1) $V_i > V_f$ (solid curves); 2)  $V_i < V_f$ (dashed curves).}
\label{figure-1}
\end{figure}

We have analyzed two quench protocols characterized by a sudden interaction strength change $\Delta V =V_f - V_i$. 
The results of the quench dynamics are shown in   Fig.\ref{figure-1}, where the deviations $\Delta \mathcal{F}_A(t) = \mathcal{F}_A(t) - \mathcal{F}_A(0)$ and $\Delta S_A(t) = S_A(t) - S_A(0)$ of the PNV and the EE with respect to their initial values are shown in black and blue colors, respectively. The solid and dashed curves refer to quenches with $\Delta V = -0.25t_0$ and $\Delta V = +0.25t_0$, respectively.
While the EE grows with time in both cases, as typically expected from a global quench~\cite{Calabrese_2005}, the dynamics of the PNV  crucially depends on the sign of $\Delta V$. Indeed, if $V_f > V_i$, the PNV decreases with time, while an increase is observed if $V_i > V_f$. This result shows that, in out of equilibrium conditions, the dynamics of EE and PNV can in fact exhibit strikingly different qualitative behaviors.
In the next section we shall compare these numerical results with predictions based on the Luttinger theory, while in Sec.\ref{sec-5} we shall comment on such departure from the expected correspondence between the behavior of EE and PNV, highlighting the difference from previous results in the literature.

\section{Comparison with quenched Luttinger liquids}
\label{sec-3}
We now aim to characterize the dynamical behavior of the PNV. 
To this end, we observe that for the two values  $V_i$ and $V_f$ of interaction strength connected by the $\Delta V$-quench, the ground state of the lattice model (\ref{hamiltonian-tV})  corresponds to two different gapless phases, whose long space-time correlations are well described by  LL  models.

One may therefore wonder whether the PNV quench dynamics can be described as a quench between LLs. Note that this is not obvious a priori, for at least two reasons. First, the quench dynamics
is far from being a smooth adiabatic crossover from one ground state to the other, since the ground state of the initial Hamiltonian $\mathcal{H}_i$ involves excited states of the final $\mathcal{H}_f$. Second, while the LL model is a continuum low-energy theory relying on approximating a lattice model spectrum as linear, the lattice model (\ref{hamiltonian-tV}) does feature a band dispersion, and its excited states involved in the quench dynamics might fall outside such linear band approximation energy range. For these reasons, the problem analyzed here is intrinsically different from the quench dynamics studies that are based on a purely LL model by construction \cite{cazalilla-2009, cazalilla_2006, mirlin_2013, Cazalilla_2016, sassetti_2016, sassetti_prb_2016}.
Yet, if the interaction strengths $V_i$ and $V_f$ are relatively small compared to the non-interacting bandwidth $4t_0$, it makes sense to attempt a description in terms of a quench within a Luttinger theory.
The LL Hamiltonian can be written as~\cite{rao-sen-review,giamarchi_book}
\begin{eqnarray}
\mathcal{H}_{LL} = \frac{\hbar u}{2\pi} \int \mathrm{d}x \left[ K (\partial_x \theta)^2 + \frac{1}{K} (\partial_x \phi)^2
\right] \quad,\label{LL-hamiltonian}
\end{eqnarray}
where $u$ is the sound velocity, $K$ is the  interaction strength parameter, while $\phi$ and $\theta$ are two conjugate bosonic fields. In terms of LL theory, the PNV are given by the variance of the field $\phi$~\cite{Song_PRB_2012}
\begin{eqnarray}
     \mathcal{F}^{LL}_A(\ell,t) = \frac{1}{\pi^2}\langle [\phi(\ell,t) - \phi(0,t)]^2\rangle\quad,
\end{eqnarray}
where  $\ell$ is the length of the subsystem $A$.
The mode expansion of the field $\phi$ at time $t=0$
is 
\begin{eqnarray}
    \phi(x, 0) = \phi_0 + \sqrt{\frac{\pi K}{2L}} \sum_{q\neq0} \frac{e^{-\alpha \vert q \vert / 2}}{\sqrt{\vert q \vert}}(e^{iqx} \hat{a}_q + e^{-iqx}\hat{a}_q^\dagger)
\end{eqnarray}
where $\hat{a}_q^\dagger$, $\hat{a}_q$ are the bosonic creation and annihilation operators, $L$ is the length of the entire system, and $\alpha$ is a short-distance cutoff. For consistency with the LL model, here we always consider $\ell \gg \alpha$. We perform the quench at time $t=0$, so that the Hamiltonian \eqref{LL-hamiltonian} is switched from $\mathcal{H}_{LL}(u_i, K_i)$ to $\mathcal{H}_{LL}(u_f, K_f)$. The continuity of the field across the quench leads us to the following Bogoliubov transformation
\begin{eqnarray}
     \hat{b}_q &=& \cosh(\beta)\hat{a}_q + \sinh(\beta)\hat{a}^\dagger_{-q} \nonumber \\
     \hat{b}_{-q}^\dagger &=& \sinh(\beta) \hat{a}_q + \cosh(\beta) \hat{a}^\dagger_{-q} \quad,\label{eq:Bogoliubov}
\end{eqnarray}
where $\hat{b}_q$ and $\hat{b}_q^\dagger$ are the post quench annihilation and creation bosonic operator, $\cosh (\beta) =  (K_i + K_f) / 2\sqrt{K_i K_f}$, and $\sinh(\beta) =  (K_i - K_f)/2\sqrt{K_i K_f}$, with $K_i$  and $K_f$ being the pre-quench and post-quench Luttinger parameters, respectively. After the quench ($t>0$), the time evolution of the bosonic operators is governed by plane waves $\hat{b}_q(t) = \hat{b}_q e^{-i\omega_q t}$, where $\omega_q = u_f \vert q \vert$. Then, one obtains
\begin{eqnarray}
  \mathcal{F}^{LL}_A(\ell,t) = \frac{K_f}{2\pi L} \sum_{q\neq 0}\frac{e^{-\alpha |q|}}{\vert q \vert} 2[1-\cos(q\ell)]  \nonumber \\
    \times [B_1 + B_2\cos(2\omega_q t)] \quad, \label{mathcal{F}A-disc}
\end{eqnarray}
where $B_1 = \cosh^2(\beta) + \sinh^2(\beta)= (K_i^2+K_f^2)/2K_i K_f$ and $B_2 = \sinh(2\beta)= (K_i^2-K_f^2)/2K_i K_f$. 
In the continuum limit, Eq.(\ref{mathcal{F}A-disc}) acquires the form
\begin{eqnarray}
 \lefteqn{ \mathcal{F}^{LL}_A(\ell,t)  = } & & \label{field_variance} \\
&=&    \frac{2 K_f}{\pi^2} \int_0^\infty \!\!\mathrm{d} q \frac{e^{-\alpha q}}{q}\sin^2\left(\frac{q\ell}{2}\right)[B_1 + B_2 \cos(2\omega_q t)] \nonumber
\end{eqnarray}
leading to the following expression
\begin{eqnarray}
   \lefteqn{ \mathcal{F}^{LL}_A(\ell,t) = \frac{B_1 K_f}{2 \pi^2}\ln \frac{\ell^2 + \alpha^2}{\alpha^2} + }   & & \label{fluctuations_full} \\
 & &   + \frac{B_2 K_f}{4\pi^2}\Big[\ln \frac{\alpha^2 + (\ell-2u_f t)^2}{\alpha^2 + (2u_f t)^2} +\ln \frac{\alpha^2 + (\ell+2u_f t)^2}{\alpha^2 + (2u_f t)^2}\Big]\,.
   \nonumber 
\end{eqnarray}
At short times $t\ll \alpha/u_f$, Eq.(\ref{fluctuations_full}) reduces to
\begin{eqnarray}\label{PNV-short-time}
\mathcal{F}^{LL}_A(\ell,t\ll \frac{\alpha}{u_f}) \simeq  \mathcal{F}_A^{LL}(\ell,0) = \frac{K_i}{\pi^2} \ln \left(\frac{\ell}{\alpha}\right)\quad,
\end{eqnarray}
which is time-independent and recovers the result of Ref.\cite{Song_PRB_2012} for the PNV characterizing the ground state of the initial Hamiltonian, which exhibits a logarithmic scaling with the subsystem size $\ell$.  

However, for intermediate timescales, $\alpha / u_f \ll t \ll \ell/(2u_f)$, Eq.(\ref{fluctuations_full}) deviates from  the value of the pre-quench ground state  by the quantity     
\begin{equation}
    \Delta \mathcal{F}^{LL}_A(\ell,t)\doteq \mathcal{F}^{LL}_A(\ell,t)-\mathcal{F}_A^{LL}(\ell,0)\quad, 
\end{equation}
which is well approximated by 
\begin{eqnarray}
     \Delta \mathcal{F}^{LL}_A(\ell,t) &\simeq &    \frac{K_f^2-K_i^2}{2\pi^2 K_i} \ln \frac{2 u_f t}{\alpha} \quad.\label{PNV-intermediate}
\end{eqnarray}
Notably, the dynamical deviation (\ref{PNV-intermediate}) is $\ell$-independent, and it scales {\it logarithmically} in time,  i.e., more slowly than the spatial area $2u_f t$ spanned by the propagating excitations.  Moreover, depending on the initial and final values of the LL parameters $K_i$ and $K_f$, the deviation $\Delta \mathcal{F}^{LL}_A(\ell,t)$   represents an increase or a decrease. In particular, if $K_f<K_i$,  the PNV decreases in time.

Finally, for timescales longer than the subsystem size times, $t\gg \ell/2u_f$, one has
\begin{equation}\label{PNV-saturation}
      \Delta \mathcal{F}^{LL}_A(\ell,t)  \simeq     \frac{K_f^2-K_i^2}{2\pi^2 K_i} \ln \left( \frac{\ell}{\alpha}\right) \quad,
\end{equation}
which saturates to a time-independent value that scales logarithmically with the subsystem size. Equation (\ref{PNV-saturation}) enables one to recover as a particular case the result obtained for a quench from a non-interacting to an interacting LL~\cite{PollmanPhysRevB.87.041109}.

In order to test whether the numerical results about the PNV dynamics of the lattice model are well captured by the analytical result Eq.\eqref{fluctuations_full} from the LL theory, one needs to express the parameter $K$ as a function of the lattice model parameters $t_0$ and $V$. In the special case of  half-filling  ($n=1/2$), one can compute  $K$   using the  Bethe Ansatz solution for the  Hamiltonian \eqref{hamiltonian-tV}~\cite{giamarchi_book,franchini_book}
\begin{eqnarray}
    K = \frac{1}{2}\Bigl(1-\frac{\cos^{-1}(V/2t_0)}{\pi}\Bigr)^{-1} \quad.
    \label{K-Bethe-ansatz}
\end{eqnarray}
Away from half-filling, where the Bethe Ansatz solution is less amenable, we have  computed $K$     exploiting  the compressibility relation for a LL, combined with first-order perturbation theory in $V/t_0\ll 1$ applied to the lattice model, finding  
\begin{equation}
    K = \sqrt{\frac{1}{1 + \frac{2Va}{\pi \hbar  v_F(n)}(1-\cos(2\pi n))}}
    \label{K-PT} \quad,
\end{equation}
where $v_F(n)$ is the Fermi velocity (details can be found in the Appendix). The non-interacting case ($V=0$) corresponds to $K=1$,  while for $n=1/2$ one recovers the result (\ref{K-Bethe-ansatz}) to first order in $V/t_0$.
 The LL parameter $K$ is a monotonously decreasing function of the density-density interaction strength $V$ of the lattice model [see Eqs.\eqref{K-Bethe-ansatz} and  \eqref{K-PT}]. Thus,  the sign of the coefficient of the logarithm in Eq.\eqref{PNV-intermediate} explains the dynamical decrease of PNV observed in Fig.\ref{figure-1} when a quench is performed from weaker to stronger interactions ($V_f>V_i$).

\begin{figure} 
\centering
\includegraphics[width=\columnwidth]{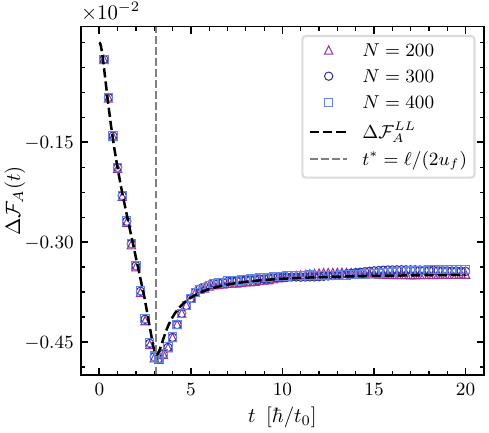}
\caption{Interaction quench on the Hamiltonian \eqref{hamiltonian-tV}, from $V_i = 0.6 t_0$ to $V_f = 0.7t_0$. The quench dynamics of the PNV is shown for a subsystem with size $\ell / a=10$ and three different realizations of the entire system size $N$. The dashed vertical gray line identifies the time $t^*$ related to the finite size $\ell$ of the subsystem.}
\label{figure-2}
\end{figure}
\begin{figure}[!tbp]
\centering
\includegraphics[width=\columnwidth]{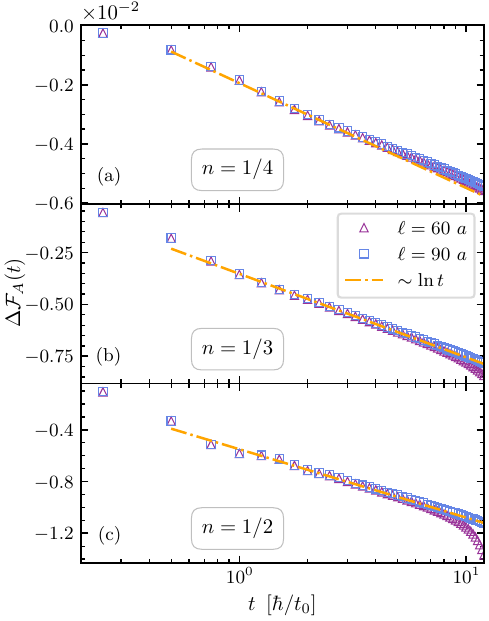}
\caption{
The time evolution of the subsystem PNV  resulting from an interaction quench from $V_i=0.6t_0$ to $V_f = 0.7t_0$  applied to the Hamiltonian \eqref{hamiltonian-tV}. The entire 1D lattice size is $N=360$ sites, whereas the subsystem size is $\ell / a=60$ (triangles) and $\ell / a=90$ (squares). Each panel refers to a different value of the filling fraction $n= N_p/N$: (a) $n=1/4$, (b) $n=1/3$ and (c) $n=1/2$.}
\label{figure-3}
\end{figure}

The explicit comparison between the numerical simulations of the PNV dynamics, obtained by evolving with TEBD the ground state resulting from DMRG, and the analytical results derived in Eq.\eqref{fluctuations_full} from the effective LL description, is shown in Fig.\ref{figure-2}. The filling fraction is set to $n=1/4$, and the only fitting parameter is the short distance cutoff $\alpha$, which has been determined through a non-linear least squares fit of Eq.\eqref{fluctuations_full} to the numerical data, and it turns out to have values on the order of the lattice spacing $a$. Notably, both the intermediate-time dynamics, characterized by a logarithmic decrease of the PNV in time,  and the late-time saturation to Eq.(\ref{PNV-saturation}) are very well captured by the quenched LL model. The numerical data are shown for three different values $N$ of the entire system, while keeping the $A$-subsystem size  $\ell$ fixed. Their overlap shows that the result is unaffected by finite-size effects of the entire system, and confirms the validity of the thermodynamic limit approximation in the considered time range.
 
Figure~\ref{figure-3} focuses on the intermediate time regime described by Eq.\eqref{PNV-intermediate}. Its three panels display $\Delta \mathcal{F}_A$ in semilog plots as a function of time, for three different values of the filling fraction and for two different subsystem sizes $\ell / a=60,90$. The linear behavior showcases that the agreement with the $\log t$ behavior for PNV predicted by the quenched LL theory is robust to the filling factor changes and to changes of the subsystem size.

\section{Breaking integrability by a Next-Nearest-Neighbors term}
\label{sec-4}
\begin{figure}[!tbp]
\centering
\includegraphics[width=\columnwidth]{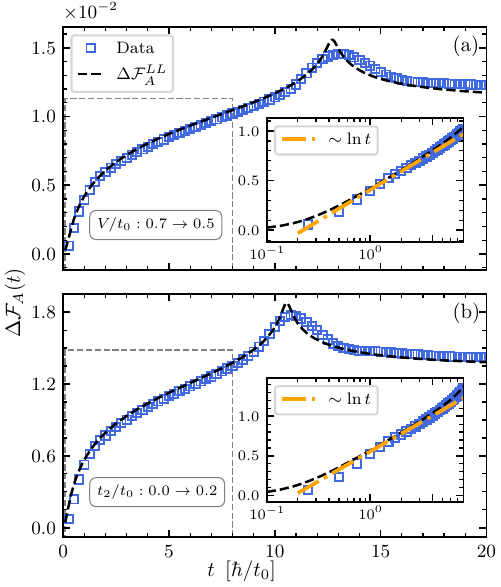}
\caption{\label{figure-4} Quenches on the Hamiltonian \eqref{hamiltonian-NNN} with an additional NNN term breaking the lattice model integrability. The system is prepared with a filling fraction $n=1/4$. The subsystem size is $\ell / a=50$ within an entire 1D lattice of  $N=400$ sites. Upper panel: quench on the interaction $V$ at fixed $t_2 = 0.1 t_0$. Lower panel: quench on the NNN hopping $t_2$ at fixed $V = 0.5 t_0$. The insets are in semi-log scale and highlight the validity of the $\ln(t)$ behavior encoded in Eq. \eqref{PNV-intermediate}.}
\end{figure}

One may wonder whether the results about the quench dynamics shown in the previous section are due to the integrability of the model in Eq.(\ref{hamiltonian-tV}). To explicitly verify that this is not the case, we have added to the Hamiltonian \eqref{hamiltonian-tV} an extra term, obtaining
\begin{eqnarray}
    \mathcal{H}=  \mathcal{H}_0
    -t_2\sum_{j=1}^{N-2}(\hat{c}^\dagger_{j}\hat{c}_{j+2} + \mathrm{H.c})   \quad. 
     \label{hamiltonian-NNN}
\end{eqnarray}
The additional term proportional to $t_2$ describes a Next-to-Nearest Neighbors (NNN) hopping and breaks the integrability of the system. Yet, as long as the system remains in a gapless phase, an effective description using the LL theory is still possible. We have analyzed two different types of quenches on the Hamiltonian \eqref{hamiltonian-NNN}, which are illustrated in Fig.\ref{figure-4}. The upper panel refers to an interaction quench with $V_i = 0.7 t_0$ and $V_f = 0.5t_0$, at a fixed $t_2$ hopping value. The lower panel displays the result of a quench on the NNN hopping amplitude $t_2$, where the $t_2$ term is switched on at time $t=0$, while keeping the interaction strength~$V$  constant during the protocol. Both quenches are performed at quarter filling ($n=1/4$), since for such value of the filling fraction both $\mathcal{H}_i$ and $\mathcal{H}_f$ describe a gapless phase \cite{wdfh-hhq1}. We used the same numerical routine as in the previous quench protocols. For both quenches, our data agree with the analytical prediction, confirming that the  LL description holds regardless of the integrability of the underlying microscopic lattice model. 

\section{Discussion and conclusions}
\label{sec-5}
In this paper, we have investigated the dynamical behavior of the PNV in an interacting 1D fermionic model undergoing a global quantum quench. Here, we would like to discuss the implications of our results.

{\it Relation to EE.} At equilibrium,
EE and PNV are known to be mutually related~\cite{Song_PRB_2011,Calabrese_EuroPhysLet_2012}. Out of equilibrium, various works have suggested that the growth of entanglement is typically accompanied by an increase in particle number fluctuations~\cite{Klich_PRL_2009, KieferEmmanouilidis_SciPostPhys_2020,Hsu_PRB_2009, Lukin_Science_2019,KieferEmmanouilidis_PRL_2020, PhysRevB.100.125139, ghosh_2022}.  
Here, we have found clear evidence that in 1D interacting gapless systems experiencing a quench, these two quantities can exhibit qualitatively different behavior. In particular, while EE always increases, the PNV can either increase or decrease, depending on the specific quench protocol (see Fig.\ref{figure-1}). This striking difference is the manifestation of the constraint imposed on the PNV dynamics by the continuity equation, which does not apply to EE.
Notably, the PNV can decrease even if the global quench injects a finite energy density into the system.  
Compared with previous studies of particle number fluctuations~\cite{Klich_PRL_2009, KieferEmmanouilidis_SciPostPhys_2020,Hsu_PRB_2009, Lukin_Science_2019,KieferEmmanouilidis_PRL_2020, PhysRevB.100.125139, ghosh_2022}, where the initial state is a classical product state and/or the evolution is governed by a disordered Hamiltonian, the peculiar behavior of PNV observed in our case originates from an initial state displaying long-range quantum correlations and a gapless post-quench Hamiltonian.

{\it LL behavior and pre-thermalization.}  
Furthermore,  we have shown that a quenched LL theory accurately captures the dynamical behavior of PNV. In particular, after a short time dynamics governed by the pre-quench ground state [see Eq.(\ref{PNV-short-time})], a crossover occurs between an intermediate-time regime where the (magnitude of the) PNV grows slowly, i.e. logarithmically in time [see Eq.(\ref{PNV-intermediate})], and a saturation regime, in which the PNV reaches a stationary value that depends logarithmically on the subsystem size $\ell$ [see Eq.(\ref{PNV-saturation})], as illustrated in Fig. \ref{figure-2}. Even though the initial quantum state is an excited state of the post-quench Hamiltonian, thermalization and an extensive scaling with $\ell$ of the PNV are significantly slowed down by the emergent LL behavior. 
Such a $\log(\ell)$-saturation regime can therefore be regarded as a pre-thermalization state, which is essentially different from the lack of thermalization in many-body localized systems~\cite{mbl-review}.  We have verified that the agreement with the LL theory is robust against variations in the filling factor, as shown in Fig.\ref{figure-3}, and against the breaking of the integrability of the lattice model, as illustrated by Fig.\ref{figure-4}. These results suggest that such a peculiar behavior of the PNV is a general feature of gapless models. 

{\it Relations to a Generalized Gibbs Ensemble.}
Although the lattice model (\ref{hamiltonian-tV}) is integrable, we do not expect that the stationary value approached by the PNV is described by a Generalized Gibbs Ensemble (GGE) of the lattice model. Indeed, the latter should lead to a linear scaling of the PNV with $\ell$, rather than the observed logarithmic one. This expectation is consistent with the fact that a saturation value scaling as $\log(\ell)$  also occurs when integrability is broken by a NNN hopping term [see Eq.(\ref{hamiltonian-NNN})]. We attribute such logarithmic behavior to the ``low-energy integrability" characterizing the LL model capturing the dynamical behavior, regardless of whether the underlying lattice model is strictly integrable at any energy. Thus, it is the  GGE at the LL level that leads to such saturation.
Indeed, the occupation of the post-quench bosonic modes, as obtained from the Bogoliubov transformation in Eq.(\ref{eq:Bogoliubov}), is given by $n_q^{(b)}\equiv\langle \hat b_q^\dagger\hat b_q\rangle=(K_i-K_f)^2/(4K_iK_f)$. 
Notably, this quantity is momentum-independent and remains finite in the limit $q\to0$, in contrast with the infrared divergence characterizing the Bose occupation of a finite-temperature LL. 
In fact, while the quench injects a finite energy density into the system, the bosonic modes retain a non-thermal occupation.
In particular, the occupation of the post-quench modes can be understood as a bosonic GGE distribution $n_q^{(b)}=\{ \exp[\hbar\omega_q/k_B T_\text{eff}(q)]-1\}^{-1}$ with a momentum-dependent effective temperature $T_\text{eff}(q)$.
To recover a finite population at zero momentum, the effective temperature must vanish for $q\to0$.
As a result, the late-time stationary PNV retains the same logarithmic scaling with $\ell$ as a critical zero-temperature state. 
The observed saturation is thus a consequence of the emergent integrability of the quadratic LL description and of the critical nature of the initial state, irrespective of the microscopic integrability of the underlying lattice model.

{\it Reaching final thermalization.} Although our numerical simulations become too demanding at longer time scales, we argue that the saturation value that we found cannot be the ultimate behavior in generic lattice models. Indeed, at extremely long time scales, the irrelevant terms not captured by the LL theory, such as band-dispersion effects, are expected to lead to deviations from the quenched LL behavior. As suggested in Ref.\cite{PhysRevA.94.013601}, these terms characterize the crossover between the $\log(\ell)$ saturation found here and the final thermalization of the subsystem characterized by an extensive PNV.

{\it Implementation with cold atoms.} Finally, we discuss some possible implementations of the model and the quench protocol that we have investigated. 
Interacting lattice models have been experimentally realized in various platforms such as ultracold atoms in optical lattices~\cite{PhysRevX.11.021036,Jepsen2020, Lukin_Science_2019}, Rydberg atoms in optical tweezers~\cite{PRXQuantum.3.020303}, and ultracold molecules~\cite{Christakis2023}.
In particular, LL behavior has been observed~\cite{naegerl_2010,jian-wei_prl_2017,Hilker_Science_2017,Salomon_Nature_2019,randall_2023,roscilde_prx_2025}.
The PNV dynamics resulting from an abrupt switching of the hopping terms was recently measured  in Ref.\cite{Wienand_NatPhys_2024}, and the time intervals explored in our work are comparable to those investigated in experiments~\cite{Wienand_NatPhys_2024,Lukin_Science_2019}. We therefore expect that the predicted effects are at experimental reach.

\begin{acknowledgments}
G.A. greatly acknowledges the Theoretical Quantum Nano-photonics group during his visit at ICFO and interesting discussions with Mark A. Oehlgrien.
\end{acknowledgments}
\nocite{*}

\appendix*
\setcounter{equation}{0}
\section{Evaluation of the $K$-constant}
In this Appendix we discuss the derivation of the LL parameter $K$ for a model with a  NNN  hopping term, modelled by Hamiltonian \eqref{hamiltonian-NNN}, for a generic filling fraction $n$.  
We exploit the following compressibility relation   for a LL~\cite{rao-sen-review,giamarchi_book} 
\begin{eqnarray}
  \frac{a}{\pi\hbar} \frac{\mathrm{d}^2 {e}(n)}{\mathrm{d}n^2}=  \frac{u}{K}\quad,
    \label{compressibility}
\end{eqnarray}
 where $u$ is the sound velocity, $a$ the lattice spacing,  and ${e}(n)$ is the energy of the entire system per lattice site, which in turn can be expressed as the sum of two terms 
 \begin{eqnarray}
     {e}(n) = {e}_0(n) + {e}_{int}(n)\quad.
 \end{eqnarray}
Here, ${e}_0(n)$ is the   contribution of the non-interacting hopping terms  ($V=0$), while $e_{int}(n)$ is the  contribution due to the nearest-neighbor density-density interaction ($V\neq 0)$. Assuming periodic boundary conditions and adopting the perturbation theory in $V/t_0\ll 1$ over the non-interacting ground state (GS), the energy contribution
  ${e}_0(n)$ is found by integrating  the   energy spectrum of the non-interacting term
\begin{eqnarray}
    \varepsilon_0(k) = -2t_0 \cos(k a) - 2t_2 \cos(2k a)
\end{eqnarray}
up to the Fermi momentum $k_F=\pi n a^{-1}$, obtaining  
 \begin{equation}
     {e}_0(n) = -2t_0 \frac{\sin(\pi n)}{\pi} - t_2 \frac{\sin(2\pi n)}{\pi}\quad.
     \label{energy density - free}
 \end{equation}  
To first order in $V/t_0$, the  ${e}_{int}(n)$ contribution is 
\begin{eqnarray}
    {e}_{int}(n) = V \left\langle (\hat{n}_j -\frac{1}{2})(\hat{n}_{j+1} -\frac{1}{2})\right\rangle_{{\rm GS}}\quad,
\end{eqnarray}
which in turn is evaluated by applying Wick's theorem 
 \begin{eqnarray}
     \langle \hat{n}_j \hat{n}_{j+1}\rangle_{\text{GS}} &=& \langle \hat{c}_{j}^\dagger \hat{c}^{}_j \rangle \langle \hat{c}_{j+1}^\dagger \hat{c}^{}_{j+1}\rangle - \langle \hat{c}_j^\dagger \hat{c}_{j+1}\rangle\langle \hat{c}_{j+1}^\dagger \hat{c}^{}_j\rangle \notag \\ &=&
     n^2 - \lvert \langle \hat{c}_j^\dagger \hat{c}^{}_{j+1}\rangle\rvert^2 \quad.
 \end{eqnarray}
In the thermodynamic limit, the correlation function $G(m) = \langle \hat{c}_j^\dagger \hat{c}^{}_{j+m}\rangle$ acquires the expression
\begin{eqnarray}
    G(m) = \int_{-k_F} ^ {k_F} \frac{\mathrm{d}(ka)}{2\pi} e^{ika m} = \frac{\sin(k_F a m   )}{\pi m}
\end{eqnarray}
returning, for $m=1$,   $G(1)  = \langle \hat{c}_j^\dagger \hat{c}_{j+1}\rangle = \sin(k_Fa) / \pi$.  The interaction term contribution to the energy per   site  is 
 \begin{eqnarray}
     e_{int}(n) = V \left[\left(n- \frac{1}{2}\right)^2 - \frac{\sin^2(\pi n)}{\pi^2}\right]\quad.
     \label{energy density - interaction}
 \end{eqnarray}
Substituting Eqs.\eqref{energy density - free} and \eqref{energy density - interaction} inside \eqref{compressibility}, we find 
\begin{equation}
    \frac{u}{K} = v_F(n) + \frac{2V a}{\pi \hbar}(1 - \cos(2\pi n))
    \label{u over K - PT}
\end{equation}
where $v_F(n) = a \left(2t_0 \sin(\pi n) + 4 t_2 \sin(2\pi n)\right)/ \hbar$ is the Fermi velocity. For a LL the parameters $u$ and $K$ are also related by $u K =v_F$. Combining with Eq.\eqref{u over K - PT}, the expressions  
 \begin{equation}
     K  = \sqrt{\frac{v_F}{v_F + \frac{2V a }{\pi  \hbar}(1-\cos(2\pi n))}} 
 \end{equation}
 and
 \begin{equation}
     u  =\sqrt{v_F\left(v_F + \frac{2Va}{\pi \hbar}(1-\cos(2\pi n)) \right)} 
 \end{equation}
  are found. The  numerical simulations data shown in  Fig.\ref{figure-4}  about the PNV quench dynamics of the   Hamiltonian \eqref{hamiltonian-NNN}  agree with the analytical predictions of Eq.\eqref{PNV-intermediate}, where the LL $K$ is determined using the method described above. The same expression for $K$ was used in plotting the dashed line in Fig.\ref{figure-3}, when the filling fraction is different from $n=1/2$ and the Bethe Ansatz solution~\cite{franchini_book} is not straightforwardly amenable.\\

\end{document}